\documentclass[a4paper,fleqn]{cas-sc}

\usepackage[numbers,sort&compress]{natbib} 
\newcommand{\norm}[1]{\left\lVert#1\right\rVert}
\newcommand{\bm}[1]{\boldsymbol{#1}}

\usepackage{graphicx}
\usepackage{subcaption}

\usepackage{mathtools}

\usepackage{array}
\usepackage{amsmath}
\usepackage{multirow}

\begin{document}
\let\WriteBookmarks\relax
\def\floatpagepagefraction{1}
\def\textpagefraction{.001}

\shorttitle{Unified benchmark for wave-equation solvers}

\shortauthors{S. Mache et~al.}

\title [mode = title]{A solver-agnostic benchmarking tool for grid-based wave-equation solvers}

\author[1,2]{Swapnil Mache}[orcid=0000-0002-4274-8442]
\cormark[1]
\cortext[cor1]{Corresponding author}
\ead{s.mache@utwente.nl}
\credit{Conceptualization, Formal analysis, Investigation, Methodology, Software, Validation, Visualization, Writing – Original Draft, Writing – Review \& Editing}



\author[2]{Michael Ktistakis}
\credit{Conceptualization, Investigation, Methodology, Software, Validation, Writing – Review \& Editing}

\author[2]{Vassilis Sarantos}
\credit{Conceptualization, Funding acquisition, Resources, Software, Supervision, Writing – Original Draft, Writing – Review \& Editing}

\author[1]{Ivo M. Vellekoop}[orcid=0000-0002-9674-7592]
\credit{Conceptualization, Formal analysis, Funding acquisition, Investigation, Methodology, Project Administration, Resources, Software, Supervision, Writing – Original Draft, Writing – Review \& Editing}

\affiliation[1]{
    organization={Biomedical Photonic Imaging Group, Faculty of Science and Technology, University of Twente}, 
    addressline={P.O. Box 217}, 
    city={Enschede}, 
    postcode={7500 AE}, 
    country={The Netherlands}
}

\affiliation[2]{
    organization={Rayfos Ltd.}, 
    addressline={Winton House, Winton Square}, 
    city={Basingstoke}, 
    country={United Kingdom}
}

\begin{abstract}
Various grid-based numerical methods are used for wave propagation simulations. However, systematic benchmarking across different methods and implementations is lacking. In this work, we present an open-source, extendable benchmarking tool to systematically compare solver performance in terms of accuracy, runtime, and memory usage. We compared five open-source and one commercial solver based on the modified Born series (MBS), pseudospectral time-domain (PSTD), and finite-difference time-domain (FDTD) methods. We found that FDTD consistently performs very poorly: for a domain of size $24\times 24\times 24$~wavelengths, even a finely sampled simulation taking over 18.5 hours resulted in 10\% error, whereas PSTD and MBS reached an error of 1\% in 12 hours and 5 seconds, respectively. We conclude that MBS is superior for computing time-harmonic solutions, whereas PSTD can have an advantage for broadband simulations in cases where a high number of single-frequency simulations are required.
\end{abstract}




\maketitle

\section{Introduction}
\label{sec:introduction}
The simulation of wave propagation is key to diverse fields such as photonics, geophysics, and acoustics. In particular, solvers for Maxwell's equations and the scalar wave equation are widely used. Maxwell's equations describe the propagation of electromagnetic waves in inhomogeneous media and are applied to problems in lithography \cite{gordon1998lithography, schiavone2001rigorous, erdmann2009lithography, lai2012review, guo2025low}, metamaterials \cite{pendry2004reversing, pendry2006controlling, schurig2006metamaterial, rottler2012route, schulz2024roadmap}, microscopy \cite{capoglu2012microscope, lyu2020numerical, munro2023tdms, shanavas2024fast}, nanophotonics \cite{maier2005plasmonics, gallinet2015numerical, saini2024mirror, huber2026hybrid}, and terahertz and radar engineering \cite{travassos2007solution, uluisik2008radar, charnley2016through, foroutan2018fdtd, gungor2022coupled}. The Helmholtz equation describes wave propagation in acoustics and seismology and can be used as a scalar approximation for light propagation in 3-dimensional systems under certain conditions \cite{born1964principles, goodman1996introduction, vanrossum1999multiple}. Many numerical methods, with an even larger number of open-source and commercial tools based on them, allow for solving wave equations in complex heterogeneous media \cite{jin2015theory}. Among these, grid-based methods are popular due to the ability to define arbitrarily complex structures and compute iterations efficiently.

The oldest and most well-known is the finite-difference time-domain (FDTD) \cite{yee1966numerical, taflove1995computational} method. In FDTD, both the temporal and spatial derivatives in Maxwell's equations are approximated by finite differences, introducing accumulating errors due to numerical dispersion \cite{taflove1988review, taflove1995computational}. That is, the phase velocity of simulated waves in the FDTD grid deviates from the physical speed of light with the wavelength, propagation direction, and discretisation \cite{taflove1988review}. Dense sampling is needed to minimise the accumulating errors, and a sampling of 10-20 points per wavelength (PPW) is commonly recommended \cite{zheng2001numerical, jin2010concluding, dwarka2021pollution}.

The pseudospectral time-domain (PSTD) \cite{liu1997pstd} method was developed in 1997 and provided an improvement over FDTD by representing the spatial derivatives exactly through Fourier transforms. The temporal derivatives, however, are still approximated by finite differences, and the method requires small time steps to ensure accuracy. 

In 2016, Osnabrugge et al. \cite{osnabrugge2016convergent} developed the modified Born series (MBS) method, which makes no finite difference approximations and does not have numerical dispersion or accumulating errors, and converges for scattering media of any size and scattering strength. MBS is a frequency-domain method that solves problems with a time-harmonic source. Implementations exist for solving the time-harmonic Maxwell's equations, the Helmholtz equation, and the time-harmonic acoustic wave equation \cite{kruger2017solution, vettenburg2019calculating, osnabrugge2021ultra, osnabrugge2016convergent, stanziola2026iterative}. If the wave equation is linear, time-dependent solutions can be obtained by solving the time-harmonic equations at different frequencies and performing an inverse Fourier transform.

Various benchmarks have shown that PSTD outperforms FDTD \cite{liu1997pstd}, and MBS outperforms both FDTD \cite{kruger2017solution, lee2022inverse, he2023euv, valantinas2024scaling} and PSTD \cite{osnabrugge2016convergent, stanziola2026iterative} in terms of accuracy, time, and/or memory efficiency. However, each comparison has been done using different solvers or custom implementations of the methods, with different geometries and criteria, and on different hardware. To the best of our knowledge, there is no systematic comparison and benchmarking of solvers across numerical methods, nor is there a standard benchmarking tool currently available. 

Here we present a unified benchmarking framework that systematically compares the performance of fundamentally different grid-based Helmholtz and Maxwell solvers on an identical footing. Thus, we benchmark the solvers on the same problems, using the same computer hardware. Our tool is open source and has a simple Python interface so that new methods can be added easily. The benchmark measures simulation time, memory usage, and accuracy compared to exact analytical solutions for scattering off a sphere and a cylinder, and for propagation in free space. We compare five popular open-source solvers based on the FDTD, PSTD, and MBS methods, and one commercial solver based on the MBS method for solving time-harmonic problems. Our benchmarking results show that the MBS solvers have superior combined accuracy, simulation time, and memory efficiency over the FDTD and PSTD solvers.

We start in Section~\ref{sec:methods} by describing the numerical methods and solvers compared in this work, the benchmarking setup, and the simplified, unified Python interface-based benchmarking tool. In Sections~\ref{sec:results_scalar} and \ref{sec:results_vector}, we present and discuss the benchmarking results for the scalar (Helmholtz) and vector (Maxwell) cases, respectively. We end with concluding remarks in Section~\ref{sec:conclusions}.

\section{Methods}
\label{sec:methods}

\subsection{Benchmarking tool}
\label{subsec:setup}
The open-source benchmarking tool is written in Python \cite{code_wavesim_benchmarks}. It can be used on both Windows and Linux (and the Windows Subsystem for Linux), as long as the solvers can be run in these environments. The tool can also run MATLAB \cite{MATLAB} or Octave \cite{octave} code, and we use the MATLAB Engine API for Python \cite{matlabengine} and the Oct2Py library \cite{silvester_oct2py}, respectively, to interface with our Python-based tool.

The approach and method for defining input structures, sources, and parameters differ across solvers, and our benchmarking tool uses a unified interface that harmonises these inputs. Thus, each solver receives the same inputs and parameters (scattering structure, source, wavelength, voxel size) and returns the output in the same format. This uniformity keeps the comparison straightforward and allows the easy addition of other solvers to the benchmark. 

The stopping criteria also differ across the solvers, and we harmonise them in the following manner. For FDTD and PSTD, we run the simulation for a fixed number of time steps. We choose this number to correspond to the time needed for a wave to propagate twice along the longest simulation dimension through the medium with the largest refractive index.

For MBS, a frequency-domain method, there is no direct notion of time. However, each iteration in the method can be associated with a pseudo-propagation distance \cite{osnabrugge2016convergent}, which allows us to fix the number of iterations corresponding to `pseudo-propagating' through the domain. Thus, although the number of time steps or iterations differs across solvers and settings, the simulated wave effectively propagates over the same distance.

For all solvers, we vary the voxel size to see how this affects the accuracy, memory usage, and computation time. For FDTD and PSTD, the solvers automatically adjust the time step when the voxel size is varied to ensure numerical stability \cite{taflove1995computational}. Thus, the simulation time for the FDTD and PSTD solvers increases with higher PPW due to an increase in the number of time steps and voxels in the simulation. For MBS, the number of iterations for a simulation stays constant irrespective of the PPW, as the (pseudo-)propagation of the solution is independent of the discretisation \cite{osnabrugge2016convergent, mache2026domain}. Thus, any increase in simulation time for the MBS solvers is only due to more voxels in the simulation. 

All other simulation settings are kept at their default values. Notably, this means different solvers use different boundary conditions: the MBS solvers use absorbing boundaries, and the other solvers use perfectly matched layers (PML) \cite{berenger1994PML}. The exact boundary thicknesses are given in the following section (Section~\ref{subsec:solvers}) along with a description of each solver.

We report the results for running the solvers on the central processing unit (CPU) and, for those solvers that support it, for running on the graphics processing unit (GPU). All the simulations were run on a workstation with a 24-core Intel Xeon W-3345 @ 3.00 GHz CPU with 128 GB RAM and an NVIDIA RTX A6000 GPU with 48 GB VRAM. The computer, running Windows 11 Pro, had Ubuntu 24.04 installed on the Windows Subsystem for Linux (WSL).

\subsection{Solvers}
\label{subsec:solvers}

\begin{table}[width=.9\linewidth,cols=3,pos=h]
\caption{The numerical methods and solvers compared in this work. FDTD: finite-difference time-domain, PSTD: pseudospectral time-domain, MBS: Modified Born series.}
\label{tab:solvers}
\begin{tabular*}{\tblwidth}{@{} LLL@{} }
\toprule
 & \textbf{Scalar (Helmholtz equation)} & \textbf{Vector (Maxwell's equations)}\\
\midrule
Numerical method & Solver Name & Solver Name\\
\midrule
\midrule
FDTD \cite{yee1966numerical} & Meep \cite{oskooi2010meep} & Meep \cite{oskooi2010meep} \\
\hline
PSTD \cite{liu1997pstd} & k-Wave \cite{treeby2010kwave, k-Wave-Python} & TDMS \cite{tdms} \\
\hline
\multirow{3}{*}{MBS \cite{osnabrugge2016convergent}} & MacroMax \cite{vettenburg2019calculating, valantinas2024scaling} & MacroMax \cite{vettenburg2019calculating, valantinas2024scaling} \\
 & WaveSim \cite{osnabrugge2016convergent, mache2026domain} & WaveSim \cite{osnabrugge2016convergent, mache2026domain} \\
 & WaveSimPro \cite{wavesimpro} & WaveSimPro \cite{wavesimpro} \\
\bottomrule
\end{tabular*}
\end{table}

In total, we benchmark five popular open-source solvers and one commercial solver (Table~\ref{tab:solvers}) for scalar and vector problems. 

Meep \cite{oskooi2010meep} (version 1.31.0) is an open-source Maxwell solver using the FDTD method for solving Maxwell's equations. Meep has a built-in feature to take the Fourier transform of the time-domain solution and output it, and we use this feature to obtain the result for a single frequency. Although Meep is not designed for scalar waves, it can solve Maxwell's equations in 2-D, which is equivalent to solving the scalar wave equation \cite{vanrossum1999multiple}, allowing us to benchmark 2-D scalar wave simulations as well. For Meep, we use PMLs of thickness four wavelengths.

We use two solvers based on the PSTD method. For the vector case, we include the Time-Domain Maxwell Solver (TDMS) \cite{tdms} (version 1.0.1), which is C++ and MATLAB-based. We use the spectral-domain mode of TDMS. For the scalar case, we include k-Wave-python \cite{k-Wave-Python} (version 0.6.3), a Python implementation of k-Wave \cite{treeby2010kwave}, an open-source acoustics toolbox designed for time-domain acoustic and ultrasound simulation. We use the pre-compiled k-Wave C++ binaries for k-Wave-python, so we refer to the solver as k-Wave in the text. We convert the refractive index map to a speed-of-light map and use it as the speed-of-sound input in k-Wave. For both PSTD solvers, we extract the field at a single frequency from the time-domain results. We simulate more iterations after steady state to obtain an accurate Fourier-transformed result, and thus we subtract the time needed for the extra iterations. We use PMLs of thickness 10 voxels for TDMS, and we use the default PML thickness of 20 voxels for 2D and 30 for 3D simulations for k-Wave.

The three MBS-based solvers, WaveSim \cite{osnabrugge2016convergent, mache2026domain, code_wavesim_python} (version 1.0.0), WaveSimPro (version 1.29.0) \cite{wavesimpro} and MacroMax \cite{vettenburg2019calculating, valantinas2024scaling, macromax} (version 0.2.2), can solve both the scalar and vector wave equations and are spectral methods for solving time-harmonic wave equations. WaveSimPro \cite{wavesimpro} is a commercial variant of WaveSim \cite{code_wavesim_python} developed by some of the authors at Rayfos Ltd. (see Funding and Disclosures). WaveSimPro ran natively on Windows, while all the other solvers ran on WSL. For the three MBS solvers, we use absorbing boundaries of thickness 10 wavelengths.

It is important to note that we compare results in the frequency domain, and this is a limitation of the current benchmarking. If time-resolved solutions are required, frequency-domain solvers need to repeat the simulations for each wavelength in the spectrum, causing a 10-100$\times$ longer computation time, while having little effect on accuracy. Additionally, we have run simulations for all solvers except Meep (FDTD) using single-precision floating-point operations. For Meep (FDTD), we used the recommended installation, which is precompiled for double precision. The double-precision floating-point operations add an overhead of approximately a factor of two in terms of the simulation time and memory usage \cite{meep_documentation}.

Lastly, most of the solvers have options for configuring parallel computing on the CPU, and we maintain uniformity across these solvers in our benchmarking. k-Wave (PSTD) and TDMS (PSTD) have the option to use multiple threads for their computation, and both solvers use the maximum number of threads by default. We observed that this leads to a significant slowdown in smaller simulations, and this parameter needs to be tuned based on the simulation problem and hardware. For Meep (FDTD), we used the parallel variant of the recommended installation, which allows computations to use multiple processors. The number of processes is also tunable, like the number of threads in k-Wave (PSTD) and TDMS (PSTD). WaveSim (MBS) uses SciPy \cite{2020SciPy-NMeth} to compute fast Fourier transforms (FFTs) on the CPU, which allows using multiple workers for parallel computation. For all four solvers, we report results for four threads/processes/workers to maintain uniformity. For the remaining solvers and/or processors, we retain the default settings.

\subsection{Problems used for benchmarking}
\label{subsec:problems}
We simulate two scenarios for the scalar case and one for the vector case. For the scalar case, we simulate the propagation of a plane wave through free space and the scattering of a plane wave by an infinitely long, homogeneous cylinder. For the vector case, we simulate the scattering of a plane wave by a sphere. An analytical solution is available for all cases, and thus the numerical accuracy of the solvers can be evaluated in addition to their time and memory performance. We use the MatScat package \cite{matscat2026schafer} to obtain the analytical solutions for the scattering of a plane wave by an infinitely long cylinder (scalar case) and a sphere (vector case).

\subsection{Benchmarking metrics}
\label{subsec:metrics}
We compare the performance of the solvers in terms of their accuracy, simulation time, and peak memory usage.

\begin{figure}
    \centering
    \includegraphics[width=\linewidth]{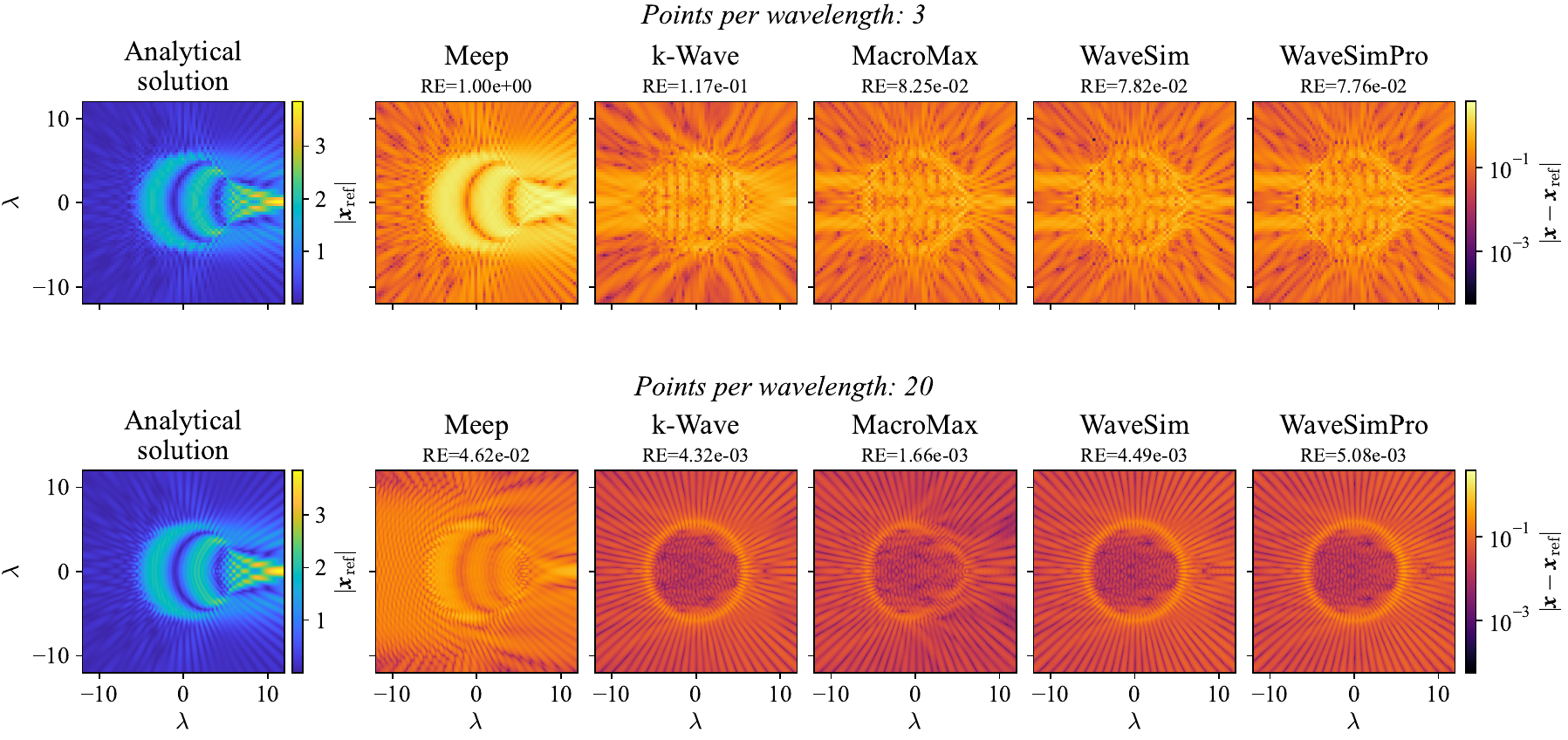}
    \caption{Simulation results for the scattering of a plane wave by a cylinder, a scalar problem of size $24\lambda\times 24\lambda$. Each row shows the analytical solution \cite{matscat2026schafer} on the left, followed by the difference between the numerical solutions from the solvers and the analytical solution. The upper and lower rows show the results for coarse (3 points per wavelength (PPW)) and fine (20 PPW) discretisation, respectively. The colour bar range is the same for all the plots showing the difference between the numerical and analytical solutions. RE: Relative error between the numerical and analytical solutions (Section~\ref{subsec:metrics}).}
    \label{fig:scalar_cylinder_grid}
\end{figure}

To report the accuracy, we use the relative error $\norm{\bm{x} - \bm{x}_{\mathrm{ref}}}_2^2/\norm{\bm{x}_{\mathrm{ref}}}_2^2$ measured between the numerical solution ($\bm{x}$) and the reference, the analytical solution ($\bm{x}_{\mathrm{ref}}$). Here $\norm{\cdot}_2$ is the $l^2$ norm. A relative error of 1 means that the result is just as accurate as performing no simulation at all (i.e., picking $\bm{x}=0$), whereas a value close to 0 corresponds to high accuracy. To take into account implementation differences between solvers resulting in a different scaling of the results, we scale the computed solutions to minimise the relative error. We consider the solution to be sufficiently accurate if the relative error is below a threshold of 0.1 (10\% error).

To compare the simulation time of the solvers, we measure the time required to run the iteration loop, excluding the pre- and post-processing times. For each solver, if the simulation time is less than 100 seconds, we repeat the simulation five times and report the average of the three shortest times to remove the effect of overheads, which are common in the first run. We set a limit of 24 hours for a single simulation run, and do not run a solver if it takes longer.

The peak memory usage for the CPU runs is measured by creating an independent process for running the simulation and recording the resident set size. The CPU peak memory usage is difficult to accurately measure as the allocation and release of physical memory are not completely deterministic. Therefore, for smaller simulations as in the time benchmarking above, we repeat the simulations five times and report the average of the lowest three values to minimise the effect of variations.

The peak memory usage for the GPU simulation runs with k-Wave (PSTD), MacroMax (MBS), WaveSim (MBS) and WaveSimPro (MBS) is obtained using a library for managing and monitoring NVIDIA GPUs \cite{pynvml}.

\section{Scalar simulations (Helmholtz equation)}
\label{sec:results_scalar}

We benchmark the solvers for the scalar wave equation on two 2-dimensional problems, both with analytical solutions available. We limit this section to 2-D problems so that we can also include Meep (FDTD), a Maxwell solver, in the comparison.

\subsection{Cylinder}
\label{subsec:scalar_cylinder}

\begin{figure}
    \centering
    \includegraphics[width=0.8\linewidth]{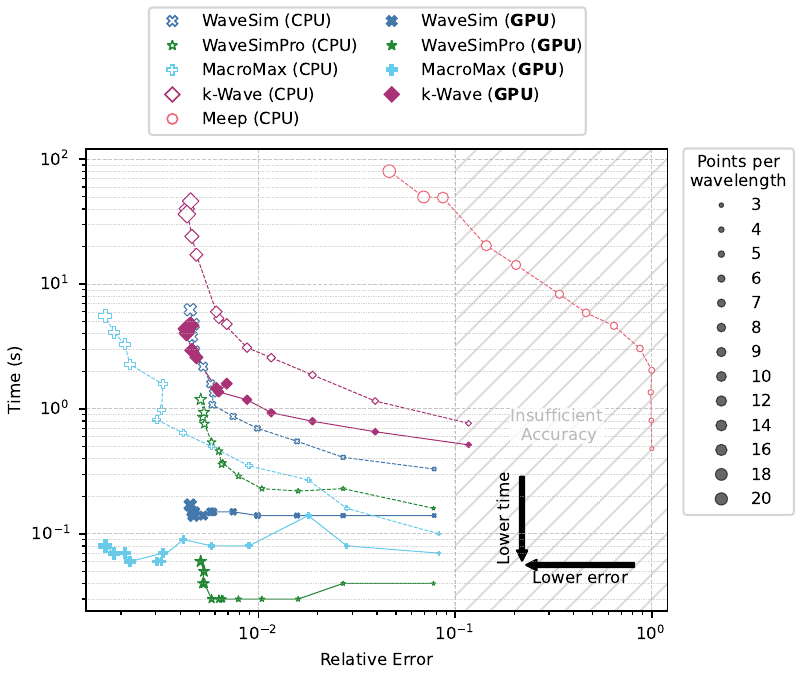}
    \caption{Simulation time for the scattering of a plane wave by a cylinder, a scalar problem of size $24\lambda\times 24\lambda$, the same as in Fig.~\ref{fig:scalar_cylinder_grid}. Relative error (x-axis) vs. simulation time in seconds (y-axis) as a function of PPW. Lower values on both the x- and y-axes are better. Each line of the same symbol shows the results for one solver on a central processing unit (CPU) (unfilled symbols connected by a dashed line) or graphics processing unit (GPU) (filled symbols connected by a solid line), with the symbol size increasing with PPW.}
    \label{fig:scalar_cylinder_time}
\end{figure}

In this comparison scenario, we simulate the scattering of a plane wave by an infinitely long cylinder. Setting the simulation to be periodic along the cylinder axis, we run a 2D simulation of size $24\lambda\times 24\lambda$, with a cylinder (a circle in the 2D simulation) of radius $6\lambda$. The background refractive index is set to $1.0$, while that of the cylinder is set to $1.2$. The voxel discretisation is varied from 3 to 20 PPW. 

Figure~\ref{fig:scalar_cylinder_grid} visualises the analytical solution (first column) and the error of the numerical solutions with respect to the analytical solution at two different PPW values, 3 (top row) and 20 points (bottom row). At just three PPW, the difference between the Meep (FDTD) and analytical solutions is significant, as expected. For the other solvers, however, the error is already much lower at three PPW and improves further for finer discretisation.

Figure~\ref{fig:scalar_cylinder_time} shows relative error and simulation time versus PPW, with both axes on a logarithmic scale. Lower values on the x- and y-axes indicate lower relative error and simulation time, respectively. The Meep (FDTD) results are shown as red circles, with symbol size increasing with PPW. The results show that Meep requires at least 16 PPW to reach the error threshold of 10\%, which is roughly in line with the recommended minimum sampling of 10-20 PPW. Coarser sampling results in highly inaccurate results, with a sampling of 10 PPW already resulting in a 30\% error. The accuracy continues to increase with denser sampling.

The k-Wave (PSTD) results are shown as purple diamonds, unfilled for simulations on the CPU and filled for those on the GPU. The error threshold is reached at four PPW, a significant improvement over Meep (FDTD). The error reduces with increasing PPW and is less than 1\% at seven PPW.

For MBS, the results for MacroMax are shown as cyan pluses, for WaveSim as blue crosses, and for WaveSimPro as green stars. As before, unfilled symbols denote simulations on the CPU, while filled symbols denote simulations on the GPU. For all three MBS solvers, the error threshold is reached at just three PPW, improving over the four PPW for k-Wave (PSTD). The error reduces with increasing PPW for the three MBS solvers and is 1\% or lower at six PPW. The MBS solvers are as accurate as or more accurate than k-Wave (PSTD) at all PPW values.

In terms of simulation time, the GPU runs are faster than the CPU runs for all solvers. The MBS solvers are the fastest, up to three orders of magnitude faster than k-Wave (PSTD) and Meep (FDTD). Note, however, that for MBS solvers on the GPU, the execution time barely depends on the PPW, indicating that the execution time for this small problem is limited by the overhead of the implementation rather than by actual computations. 

\begin{figure}
    \centering
    \includegraphics[width=0.6\linewidth]{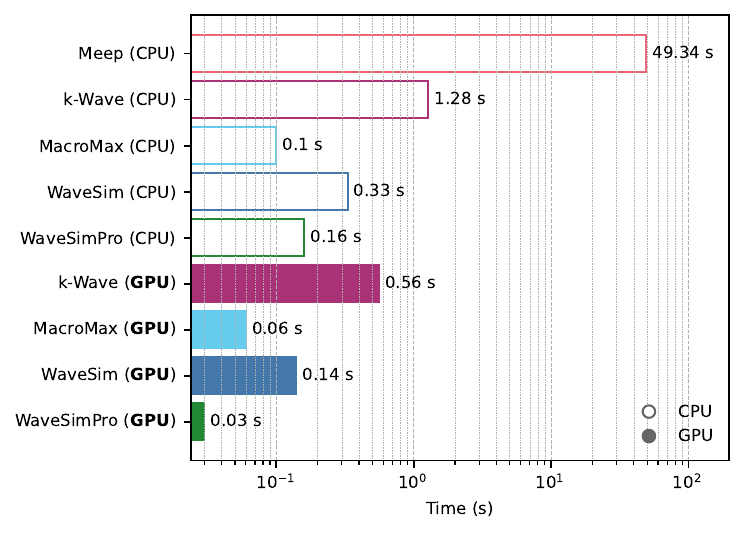}
    \caption{Simulation time to reach a relative error of $10\%$ for the scattering of a plane wave by a cylinder, a scalar problem of size $24\lambda\times 24\lambda$, the same as in Figs~\ref{fig:scalar_cylinder_grid} and \ref{fig:scalar_cylinder_time}.}
    \label{fig:scalar_cylinder_benchmark}
\end{figure}

Figure~\ref{fig:scalar_cylinder_benchmark} shows the time needed for each solver to reach the 10\% relative error threshold, with the x-axis (time in seconds) on a logarithmic scale. Thus, we select the first point below 10\% relative error from Fig.~\ref{fig:scalar_cylinder_time}, corresponding to 16 PPW for FDTD, 4 PPW for PSTD, and 3 PPW for MBS, to generate Fig.~\ref{fig:scalar_cylinder_benchmark}. Unfilled bars denote simulations on the CPU, while filled bars denote simulations on the GPU. The results show that the MBS solvers are 4-19$\times$ faster than k-Wave (PSTD), and k-Wave is 39-88$\times$ faster than Meep (FDTD).

The benchmark results in this section show that both PSTD and MBS have a significantly lower error than FDTD and already achieve the 10\% relative error threshold at 3-4 PPW. In terms of simulation time, the MBS solvers are the fastest, followed by k-Wave (PSTD) and Meep (FDTD).

\subsection{Free space propagation (2D)}
\label{subsec:scalar_freespace_2d}
In this benchmark, we simulate the propagation of a plane wave through free space for two domain sizes to investigate the effect of system size on accuracy. For both 2-dimensional scalar simulations, one of size $50\lambda\times 10\lambda$ and another of size $200\lambda\times 10\lambda$, the plane wave propagates along the longer axis (x-axis), and the boundaries are set to be periodic in the y-axis, perpendicular to the propagation direction. The voxel discretisation is varied from 3 to 40 PPW.

\begin{figure}
    \centering
    \begin{subfigure}[b]{0.455\textwidth}
        \includegraphics[width=\textwidth]{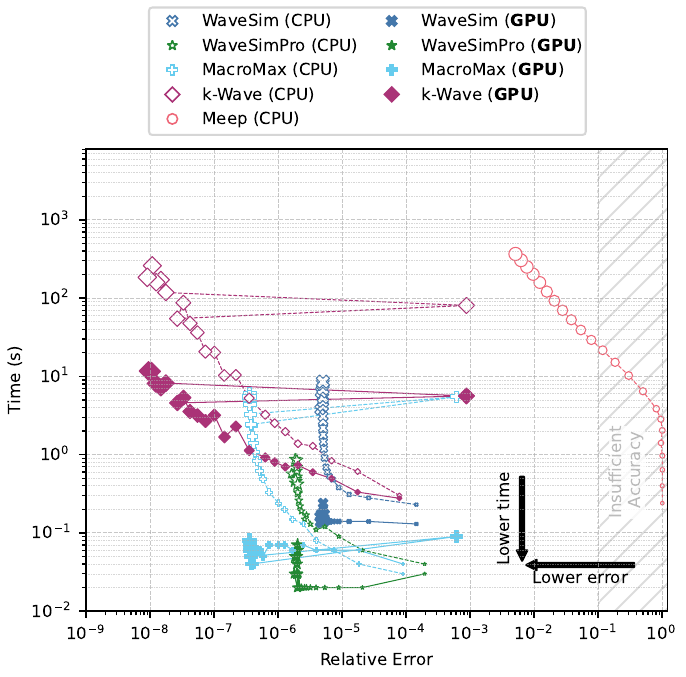}
        \caption{$50\lambda\times 10\lambda$}
        \label{subfig:scalar_freespace_2d_50x10_time}
    \end{subfigure}
    \begin{subfigure}[b]{0.539\textwidth}
        \includegraphics[width=\textwidth]{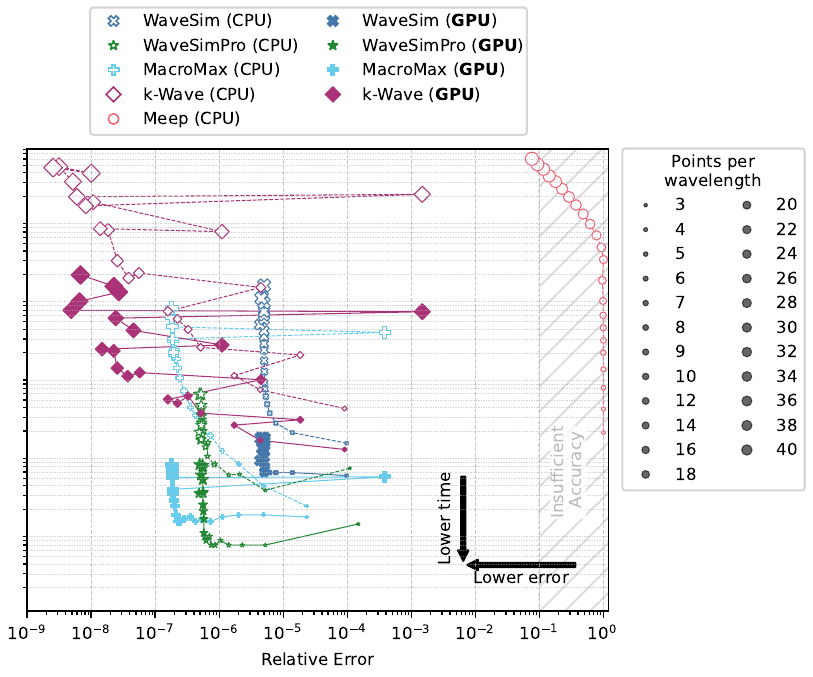}
        \caption{$200\lambda\times 10\lambda$}
        \label{subfig:scalar_freespace_2d_200x10_time}
    \end{subfigure}
    \caption{Simulation time for scalar, free-space propagation in 2D simulations of size (a) $50\lambda\times 10\lambda$ and (b) $200\lambda\times 10\lambda$. Relative error (x-axis) vs. simulation time in seconds (y-axis) as a function of PPW. Lower values on both the x- and y-axes are better. Symbols are the same as in Fig.~\ref{fig:scalar_cylinder_time}.}
    \label{fig:scalar_freespace_2d_time}
\end{figure}

Figure~\ref{fig:scalar_freespace_2d_time} shows the relative error and simulation time as a function of PPW for the two simulation sizes, $50\lambda\times 10\lambda$ (Fig.~\ref{fig:scalar_freespace_2d_time}a) and $200\lambda\times 10\lambda$ (Fig.~\ref{fig:scalar_freespace_2d_time}b). Both axes in both subplots are on a logarithmic scale and have the same limits. The symbols are the same as in Fig.~\ref{fig:scalar_cylinder_time}.

The results for Meep (red circles) show that the FDTD solver requires at least 20 PPW to reach the error threshold of 10\% for the simulation of size $50\lambda\times 10\lambda$ (Fig.~\ref{fig:scalar_freespace_2d_time}a). For the larger simulation of size $200\lambda\times 10\lambda$ (Fig.~\ref{fig:scalar_freespace_2d_time}b), Meep requires 38 PPW to reach the error threshold. Higher PPW are needed if the wave propagates over a larger distance due to numerical dispersion; that is, the difference between the numerical and analytical wavenumbers accumulates with propagation due to errors caused by the finite-difference approximation. This effect can be seen in one dimension, with the numerical wavenumber $\tilde{k}$, which differs from the analytical wavenumber $k=\frac{2\pi}{\lambda}$, given by \cite{schneider1999fdtd, kruger2017solution}
\begin{equation}
    \label{eq:numerical_dispersion}
    \tilde{k} = \frac{2}{\Delta x} \sin^{-1}\left(\frac{1}{S} \sin\left(\frac{\pi S}{\textrm{PPW}}\right)\right) = k + \frac{\pi^3\left(1-S^2\right)}{3\lambda\textrm{PPW}^2} + \frac{2}{\Delta x}\mathcal{O}\left(\left(\frac{\pi S}{\textrm{PPW}}\right)^4\right),
\end{equation}
where $S = c\Delta t/\Delta x$ is the Courant number \cite{courant1928partiellen}, $c$ is the speed of light in the material, $\Delta x$ and $\Delta t$ are the spatial and temporal step sizes, respectively, $\textrm{PPW} = \lambda / \Delta x$, and $\lambda$ is the wavelength. The $\textrm{PPW}$ required to keep the phase lag below a maximum $\phi_\textrm{max}=\left(\tilde{k} - k\right)L$ for a wave propagating once over size $L$ is then given by
\begin{equation}
    \textrm{PPW} \geq \sqrt{\frac{ \pi^3 \left( 1-S^2 \right) L}{3 \lambda \phi_\textrm{max}}},
    \label{eq:fdtd_ppw}
\end{equation}
showing that $\textrm{PPW}$ should scale with the square root of $L$. For instance, to maintain the error constant at 1 radian, assuming $S=0.5$ in Eq.~\ref{eq:fdtd_ppw}, a wave propagating $50$ wavelengths requires a sampling of 20 PPW, while one propagating $200$ wavelengths, four times as long, requires twice the PPW. Our benchmarking result is consistent with the above observation that Meep (FDTD) needs more PPW to maintain accuracy for a larger structure. For a fixed Courant number, the number of time steps and thus the simulation time also increases with the simulation size. The time scaling for a simulation domain of size $L$ in each of the $D$ dimensions, with wavelength $\lambda$ is then given by \cite{kruger2017solution}
\begin{equation}
    \mathcal{O}\left( \frac{L^{1.5(D+1)}}{\lambda^{1.5(D+1)}} \right).
    \label{eq:time_scaling_fdtd}
\end{equation}
In contrast, the error for k-Wave (PSTD) and MBS does not increase with simulation size. For PSTD and MBS, the computation of the Fourier transform determines the highest runtime complexity per iteration and is given by $\mathcal{O}\left( N^D log N^D \right)$, where $N$ is the number of voxels in each of the $D$ dimensions. The time scaling for a simulation is given by
\begin{equation}
    \mathcal{O}\left( \frac{L^{D+1}}{\lambda^{D+1}} log\left( \frac{L^D}{\lambda^D} \right) \right),
    \label{eq:time_scaling_pstd_mbs}
\end{equation}
where the $+1$ factor in the $L^{D+1}/\lambda^{D+1}$ term is due to the additional time steps (in PSTD) and iterations (in MBS). For MBS, the number of iterations does not depend on the simulation domain size but on the refractive index contrast in the domain \cite{osnabrugge2016convergent, mache2026domain}. Thus, if the contrast is constant, the number of iterations is also constant, irrespective of the simulation size. Eq.~\ref{eq:time_scaling_pstd_mbs} shows that the time scaling is more favourable for PSTD and MBS than for FDTD (Eq.~\ref{eq:time_scaling_fdtd}).

\begin{figure}
    \centering
    \begin{subfigure}[b]{0.495\textwidth}
        \centering
        \includegraphics[width=\linewidth]{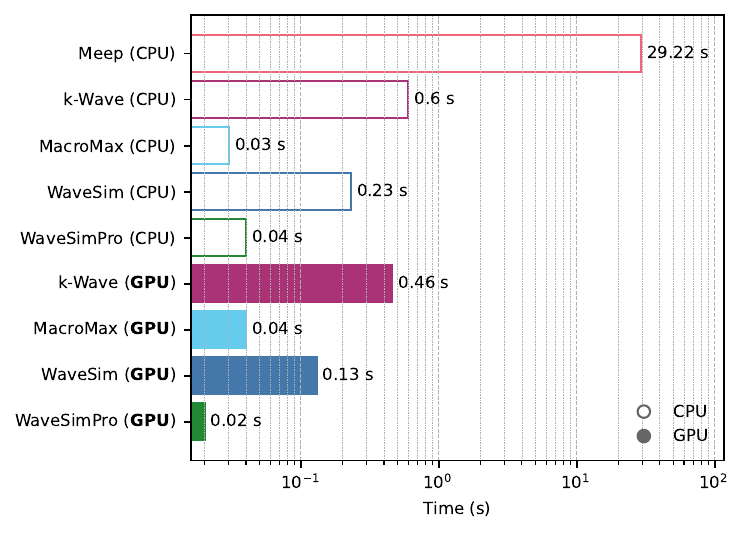}
        \caption{$50\lambda\times 10\lambda$}
    \end{subfigure}
    \hfill
    \begin{subfigure}[b]{0.495\textwidth}
        \centering
        \includegraphics[width=\linewidth]{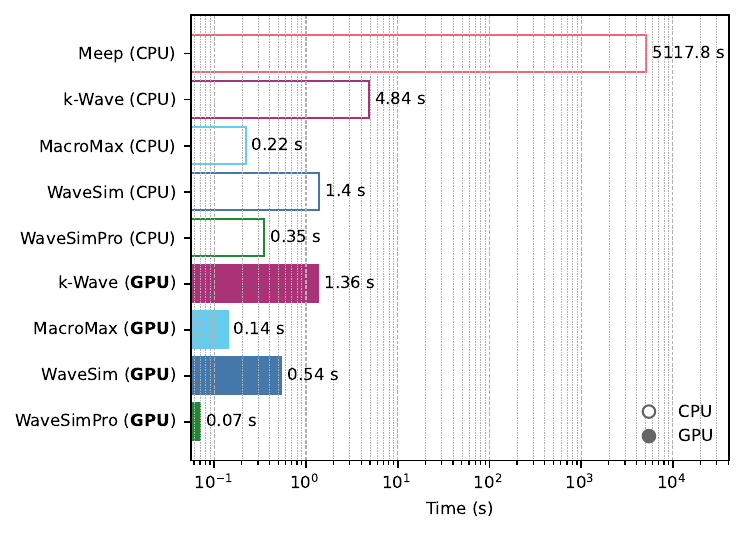}
        \caption{$200\lambda\times 10\lambda$}
    \end{subfigure}
    \caption{Simulation time to reach a relative error of $10\%$ for scalar, free-space propagation in 2D simulations of size (a) $50\lambda\times 10\lambda$ and (b) $200\lambda\times 10\lambda$, the same problem as in Fig.~\ref{fig:scalar_freespace_2d_time}.}
    \label{fig:scalar_freespace_2d_benchmark}
\end{figure}

For k-Wave (PSTD) (purple diamonds, unfilled for CPU and filled for GPU simulations), the error threshold is reached for both simulation sizes with just three PPW. For a homogeneous medium, the k-Wave results are not affected by numerical dispersion due to a correction factor that exactly compensates for the dispersion \cite{kwave_user_manual, treeby2012modeling}. Although this correction is not exact when there are heterogeneities in the structure, it still reduces the numerical dispersion \cite{treeby2012modeling}. With increasing PPW, however, the error varies erratically, though always staying below the error threshold. This erratic behaviour could be a numerical effect resulting from the finite length of the FFT used in the Fourier pseudospectral method, as explained in the k-Wave user manual (\cite{kwave_user_manual}, Section 2.8). 

All the MBS solvers, MacroMax (cyan pluses), WaveSim (blue crosses), and WaveSimPro (green stars), reach the error threshold with just three PPW for both simulation sizes. The error decreases with higher PPW and plateaus as the discretisation approaches 40 PPW. This plateauing results from the absorbing boundaries used for the solvers, and increasing the boundary width reduces the error. The error, however, is higher than that for k-Wave (PSTD), which uses PMLs \cite{berenger1994PML, liu1997pstd} that tackle reflections from the edge of the domain better.

The simulation times for the MBS solvers on the GPU do not vary significantly with discretisation for the smaller simulation size, indicating that at this size the overhead of the algorithm dominates over the variation in the number of voxels. WaveSimPro (GPU) is the fastest solver for both simulation sizes. 

Although MacroMax (MBS) is one of the fastest, the solver has some instabilities at higher numbers of iterations, and the number of iterations had to be limited until the residue value reached $10^{-4}$ to prevent the solution from exploding. Despite this workaround, the error varies erratically for two PPW values. Thus, in the reported MacroMax results, the lower simulation time is partly due to the number of iterations being lower than what is needed to propagate twice through the longest dimension of the domain. 

Figure~\ref{fig:scalar_freespace_2d_benchmark} shows the time needed for each solver to reach the 10\% relative error threshold for the two simulation sizes in Fig.~\ref{fig:scalar_freespace_2d_time}, with the x-axis (time in seconds) on a logarithmic scale for both. The results show that WaveSimPro (MBS) and MacroMax (MBS) are the fastest to reach the threshold for both simulation sizes, followed by WaveSim (MBS) and k-Wave (PSTD). Meep (FDTD) is the slowest solver in both cases, mainly due to the high PPW (20 and 38 for the smaller and larger simulation sizes, respectively) that Meep requires to reach the threshold. It is also in part due to the additional time added by the double-precision floating-point operations.

The MBS solvers are up to $20\times$ faster than k-Wave (PSTD) for the time-harmonic (scalar) problems benchmarked in Section~\ref{subsec:scalar_cylinder} and the current Section~\ref{subsec:scalar_freespace_2d}. This speed-up indicates that MBS also outperforms PSTD for broadband simulations with up to $20$ frequencies, as that many single-frequency MBS simulations needed to be run can finish within the same time as one PSTD time-domain simulation. Further, the MBS simulations can be run in parallel as they are not interdependent, offering an advantage to MBS if multiple CPUs or GPUs can be leveraged for the computations.

The free-space propagation benchmark results in this section show that FDTD error increases with simulation size due to numerical dispersion. Denser sampling is needed to keep the error constant, limiting the simulation size. This trade-off between accuracy and simulation size indicates that FDTD cannot simulate larger domains accurately in practice. 

\section{Vector simulation (Maxwell's equations)}
\label{sec:results_vector}

\begin{figure}
    \centering
    \includegraphics[width=0.8\linewidth]{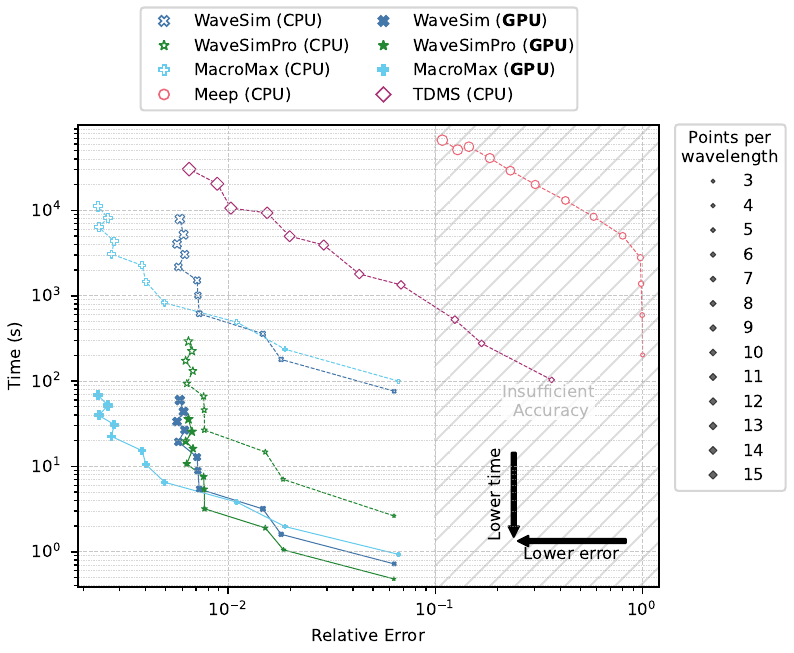}
    \caption{Simulation time for the scattering of a plane wave by a homogeneous sphere, a vector problem of size $24\lambda\times 24\lambda\times 24\lambda$. Relative error (x-axis) vs. simulation time in seconds (y-axis) as a function of PPW. Lower values on both the x- and y-axes are better. Symbols are the same as in Fig.~\ref{fig:scalar_cylinder_time}, except that the PSTD solver is TDMS and only has a CPU variant.}
    \label{fig:vector_mie_time}
\end{figure}

We benchmark the solvers on a vector problem with an analytical solution available from Mie theory \cite{matscat2026schafer}. For the vector case, the PSTD solver included is TDMS \cite{tdms}.

\subsection{Mie sphere (3D)}
\label{subsec:vector_mie}
In this comparison scenario, we simulate the scattering of a plane wave by a homogeneous sphere. The sphere has a radius of $6\lambda$, and the 3D simulation is of size $24\lambda\times 24\lambda\times 24\lambda$. The background refractive index is set to $1.0$, while that of the sphere is set to $1.2$. The voxel discretisation is varied from 3 to 13 PPW or until the solver reaches an error below the 10\% threshold.

Figure~\ref{fig:vector_mie_time} shows the relative error and simulation time as a function of PPW, with both axes on a logarithmic scale. Meep (FDTD) results (red circles) show that the solver reaches an error close to the threshold (10.8\%) at 15 PPW, a simulation that takes over 18 hours. Extrapolating, the solver would require approximately 16 PPW to reach an error below the threshold. We did not simulate at 16 PPW as it would possibly exceed our set limit of 24 hours for a simulation. 

In contrast, TDMS (PSTD) (purple diamonds) reaches the error threshold with six PPW. The error reduces with increasing PPW and is less than 1\% at 12 PPW. There is a significant difference in accuracy between k-Wave (PSTD) in Section~\ref{sec:results_scalar} and TDMS in this section. This discrepancy is due to the numerical dispersion compensation in k-Wave \cite{kwave_user_manual, treeby2012modeling}.

The MBS solvers reach the threshold with just three PPW. The error reduces with increasing PPW, reaching 1\% or lower at six PPW. The error plateaus as the discretisation approaches 13 PPW, a result of the absorbing boundaries used for the solvers, as discussed in Section~\ref{subsec:scalar_freespace_2d}. In terms of simulation time, the MBS solvers are up to three orders of magnitude faster than Meep (FDTD) and TDMS (PSTD).

\begin{figure}
    \centering
    \includegraphics[width=0.6\linewidth]{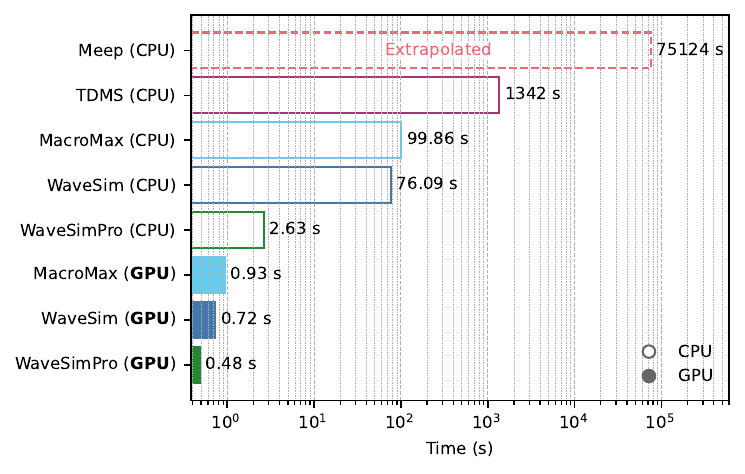}
    \caption{Simulation time to reach a relative error of $10\%$ for the scattering of a plane wave by a homogeneous sphere, a vector problem of size $24\lambda\times 24\lambda\times 24\lambda$, the same as in Fig.~\ref{fig:vector_mie_time}.}
    \label{fig:vector_mie_benchmark}
\end{figure}

Figure~\ref{fig:vector_mie_benchmark} shows the time needed for each solver to reach the 10\% relative error threshold, with the x-axis (time in seconds) on a logarithmic scale. The MBS solvers on the GPU reach the threshold within a second, while TDMS (PSTD) and Meep (FDTD) require 1.5 and 21 hours, respectively.

\begin{figure}
    \centering
    \includegraphics[width=0.5\linewidth]{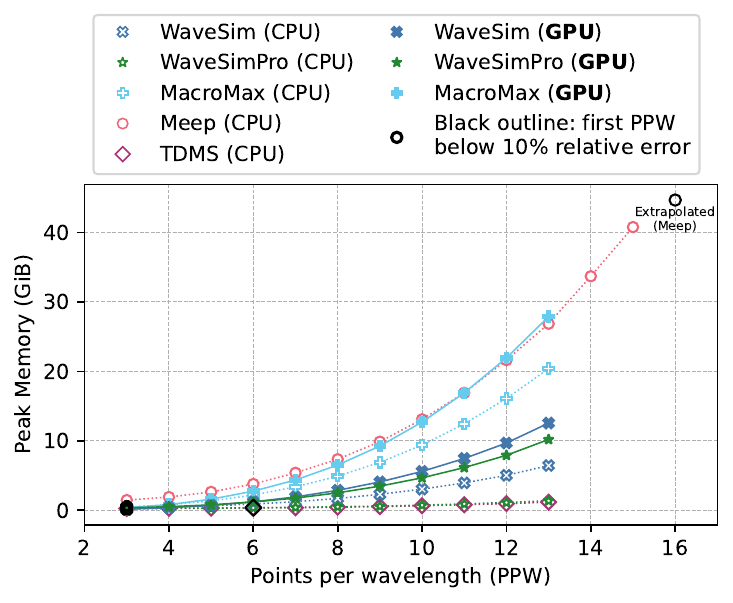}
    \caption{Memory usage for the scattering of a plane wave by a homogeneous sphere, a vector problem of size $24\lambda\times 24\lambda\times 24\lambda$, the same as in Figs~\ref{fig:vector_mie_time} and \ref{fig:vector_mie_benchmark}. PPW (x-axis) vs. peak memory in GiB (y-axis). Lower values on both the x- and y-axes are better. Symbols are the same as in Fig.~\ref{fig:scalar_cylinder_time}, except that the PSTD solver is TDMS and only has a CPU variant. The black outline for a marker denotes the first PPW value for a solver where the relative error is below 10\%.}
    \label{fig:vector_mie_memory}
\end{figure}

\begin{figure}
    \centering
    \includegraphics[width=0.6\linewidth]{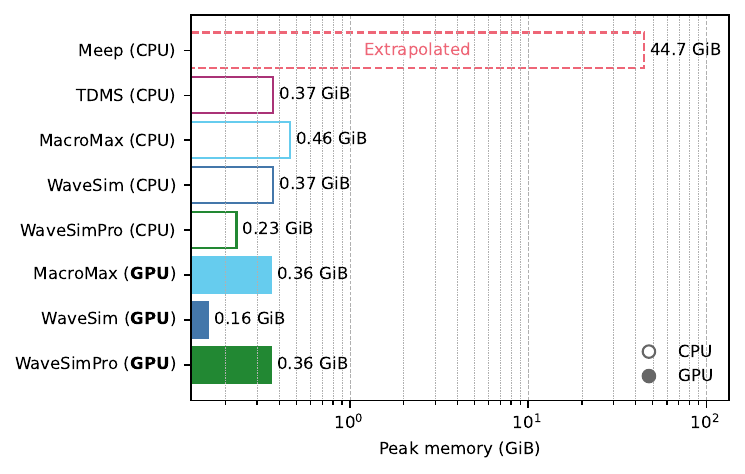}
    \caption{Memory usage to reach a relative error of $10\%$ for the scattering of a plane wave by a homogeneous sphere, a vector problem of size $24\lambda\times 24\lambda\times 24\lambda$, the same as in Figs~\ref{fig:vector_mie_time}-\ref{fig:vector_mie_memory}.}
    \label{fig:vector_mie_memory_benchmark}
\end{figure}

Figure~\ref{fig:vector_mie_memory} shows PPW (x-axis) versus peak memory usage (y-axis) for all the solvers. The meaning of the symbols is the same as in Fig.~\ref{fig:vector_mie_time}. For each solver, the data point from Fig.~\ref{fig:vector_mie_time} at which the error is below the 10\% threshold is highlighted with a black outline, corresponding to 16 PPW for FDTD (extrapolated), 6 PPW for PSTD, and 3 PPW for MBS. These data points are plotted in Figure~\ref{fig:vector_mie_memory_benchmark}, with the x-axis (peak memory in GiB) on a logarithmic scale. The results show that the MBS solvers WaveSim (GPU) and WaveSimPro (CPU) require the least memory to reach the error threshold, followed closely by the other MBS solvers and TDMS (PSTD), all requiring less than 0.5 GiB. Meep (FDTD) requires approximately 45 GiB of memory, corresponding to 16 PPW, based on extrapolating the available results.

The memory scaling for FDTD, PSTD, and MBS scales with the number of voxels and is given by $\mathcal{O}\left(N^D\right)$ for a $D$-dimensional problem with $N$ voxels in each dimension. However, for FDTD, when taking into account that the PPW must be increased ($\propto \sqrt{L/\lambda}$) to keep the phase error constant (Eq.~\ref{eq:fdtd_ppw}), the memory scaling is given by 
\begin{equation}
    \label{eq:memory_scaling_fdtd}
    \mathcal{O}\left( {L^{1.5D}}/{\lambda^{1.5D}} \right). 
\end{equation}
In contrast, the scaling expressed in the same form for MBS and PSTD is 
\begin{equation}
    \label{eq:memory_scaling_pstd_mbs}
    \mathcal{O}\left( L^D/\lambda^D \right). 
\end{equation}
Thus, the memory scaling is more favourable for PSTD and MBS than for FDTD, highlighting the limitation of FDTD for larger simulations.

This benchmarking scenario highlights the combined superior accuracy, simulation time, and memory efficiency of the MBS solvers as compared to the PSTD and FDTD solvers. 

\section{Conclusions}
\label{sec:conclusions}
We have developed a unified benchmarking tool for wave propagation solvers and compared five popular open-source solvers based on the FDTD \cite{yee1966numerical, taflove1995computational}, PSTD \cite{liu1997pstd}, and MBS \cite{osnabrugge2016convergent} methods, and one commercial solver based on MBS, for solving time-harmonic problems. We compared the performance of the six solvers using the same computer hardware and on the same three problems: two scalar problems solving the Helmholtz equation and one vector problem solving Maxwell's equations. The benchmarking compared the simulation time, memory usage, and accuracy against analytical solutions, and shows that the MBS method is better than FDTD and PSTD for time-harmonic problems.

The results show that the FDTD solver is the least accurate for all problems considered and requires much higher PPW than the PSTD and MBS solvers to reach a relative error below 10\%. Further, the PPW needed scales with the square root of the simulation size, which translates to more memory and, for a fixed Courant number, more time steps and thus a longer simulation time. For instance, for a 3D simulation that is $2\times$ larger, the PPW needs to increase by $\sqrt{2}$ to keep the error constant (Eq.~\ref{eq:fdtd_ppw}), resulting in a 22.6-fold increase in memory (Eq.~\ref{eq:memory_scaling_fdtd}) and a 64-fold increase in computation time (Eq.~\ref{eq:time_scaling_fdtd}). Thus, FDTD is not practical for accurately simulating light propagation in large structures.

PSTD provides a significant improvement over FDTD in terms of accuracy and the PPW needed to attain it. In our benchmarks, both PSTD solvers required 3-6 PPW to reach a relative error below 10\%. PSTD is also 1-3 orders of magnitude faster and uses up to two orders of magnitude less memory than FDTD. 

MBS outperforms both FDTD and PSTD for time-harmonic simulations in terms of accuracy, memory usage, and time. For the problems we benchmark, MBS needs only three PPW to give accurate results (relative error $<10\%$), and it is therefore more memory-efficient than FDTD and even slightly more efficient than PSTD. And in contrast to FDTD, the PPW needed remains unchanged irrespective of problem size. In terms of simulation time, MBS is as fast as or up to 3 orders of magnitude faster than PSTD, depending on the problem and tool. Thus, MBS has an advantage for simulating time-harmonic problems. For broadband simulations, k-Wave (PSTD) can be the better choice for scalar waves if multiple single-frequency MBS simulations take longer. In terms of memory usage, the MBS solvers and TDMS (PSTD) are the most memory-efficient.

Comparing the results on the CPU versus the GPU, we found that GPU runs are up to $100\times$ faster. However, speed is not the only consideration in practice. Particularly, for large simulations, the possibility to expand the main working memory more flexibly makes it feasible to run such simulations on the CPU \cite{papp2021application, cooper2024speed}. As seen in Section~\ref{subsec:vector_mie}, the optimised code for WaveSimPro (CPU) is less than a factor of six slower than the GPU runs of the MBS solvers, making it an attractive option for very large structures.

There exist fine-tuning opportunities for all methods, such as compiling Meep (FDTD) for single precision or changing the number of threads/processes/workers. However, such optimisations are unlikely to change the main conclusions of this work. For instance, although additional time and memory are needed by Meep (FDTD) due to the double-precision floating-point operations, this may only account for a difference of approximately a factor of two \cite{meep_documentation}. 

Our open-source benchmarking tool was designed with a unified and simple Python interface, so that it is readily extendable to other solvers and structures. Therefore, this tool will offer the research community a systematic way to compare solvers, benchmark them against existing open-source and commercial solutions, and make an informed choice about the right solver for their simulations.


\section*{Funding}
This work was supported by the ERC Proof of Concept grant WAVESIM (number 101069402), the Eurostars grant MOBOS (number 6630), and a Vici grant (number 21646) by the Dutch Research Council (NWO). This work was also supported in part by Rayfos Ltd., which provided complimentary commercial software licenses for WaveSimPro (MBS) and access to their computational workstations for running the benchmarking simulations.

\section*{Acknowledgment}
We thank Evangelos Marakis and Lantian Chang for motivating discussions, and Mirthe Bronkhorst for proofreading the manuscript.

\section*{Disclosures}
Authors SM and IMV are the primary developers of WaveSim (MBS). Authors MK and VS are current employees and hold financial/equity interests in Rayfos Ltd., the developer of WaveSimPro (MBS). SM was previously an employee of Rayfos Ltd. WaveSimPro (MBS) is proprietary commercial software developed by Rayfos Ltd. in collaboration with the authors SM and IMV that builds upon the open-source architecture of WaveSim (MBS). Rayfos Ltd. provided a complimentary software license, technical support, and access to their computational workstations for running the benchmarking simulations. To ensure the objectivity and reproducibility of the benchmarking results, all simulation scripts, with standardised inputs, have been made available in the public repository \cite{code_wavesim_benchmarks}. The authors declare no other competing financial or professional interests.

\section*{Data Availability Statement}
The open-source Python code for WaveSim \cite{code_wavesim_python} and the benchmarking code \cite{code_wavesim_benchmarks} are available on GitHub.


\printcredits

\bibliography{wavesim_compare}

\end{document}